\documentclass[conference]{IEEEtran}
\IEEEoverridecommandlockouts

\usepackage{cite}
\usepackage{comment}
\usepackage{amsmath,amssymb,amsfonts}
\usepackage{graphicx}
\usepackage[caption=false,font=footnotesize]{subfig}
\usepackage{textcomp}
\usepackage{xcolor}
\usepackage{tikz}
\usetikzlibrary{arrows.meta}

\graphicspath{{figures/}}

\newif\ifminarch
\minarchtrue
\newif\ifmarketarch
\marketarchfalse

\newcommand{\Rcross}{\mathbf{R}_v^{\mathrm{cross}}}

\begin{document}

\title{Nosy Neighbors: Real-Time Cross-Operator \\ SRS Acquisition with O-RAN dApps\vspace{-0.3cm}}
\author{\IEEEauthorblockN{Alberto Ceresoli, Marco Mezzavilla, Ilario Filippini, Antonio Capone}
\IEEEauthorblockA{Dipartimento di Elettronica, Informazione e Bioingegneria (DEIB),
Politecnico di Milano, Milan, Italy\\
\{name.surname\}@polimi.it}\vspace{-1cm}
}

\maketitle

\begin{abstract}
Cooperative spectrum sharing enables operators to reuse the same band through spatial interference suppression but requires knowledge of cross-operator channel covariances. We demonstrate their over-the-air acquisition using standard uplink sounding reference signals (SRSs) from unmodified UEs. A broker xApp exchanges only SRS configurations and timing advance across operators, while a real-time dApp at each gNB reconstructs foreign SRSs despite timing misalignment and local interference, updating their spatial covariance at every occasion. An OCUDU testbed with two operators and commercial UEs demonstrates simultaneous bidirectional acquisition, processing all 100 SRS occasions/s per gNB using approximately 3\,\% of one CPU core and achieving over 99.9\,\% sequence validation under same-resource SRS collisions through joint channel estimation.
\end{abstract}


\section{Introduction}
\label{sec:intro}
Exclusive per-operator spectrum allocations lead to inefficient utilization under heterogeneous traffic loads~\cite{tehrani2016licensed}. Large antenna arrays enable an alternative sharing paradigm in which operators reuse the entire band while allocating a fraction of their spatial degrees of freedom to suppress inter-operator interference. With suitable cooperation, this approach can outperform both orthogonal partitioning and non-cooperative reuse~\cite{jorswieck2014spectrum}. As shown in~\cite{ceresoli2026shades}, most of this gain can be achieved using only long-term spatial channel covariances toward the other operator's user equipments (UEs). However, their practical acquisition remains an open problem.

Uplink sounding reference signals (SRSs) already provide a means to acquire this information. Although intended for the serving gNB, SRSs can also be received by another operator's gNB (a foreign gNB), which typically does not process them. Exploiting foreign SRS reception to estimate foreign UEs' spatial channel covariances raises four challenges. 
\emph{Information:} SRS parameters (comb, slot, sequence, and TA) are configured per UE by its serving operator. Neither O-RAN service models~\cite{oran-e2sm-rc} nor NRPPa exchanges through the core network~\cite{3gpp-ts38455} provide mechanisms for sharing them across operators. \emph{Alignment:} foreign SRS arrive \emph{misaligned} because UEs synchronize their uplink transmissions to their serving gNBs. Beyond hardware timing offsets, differential propagation delays toward serving and foreign gNBs may shift SRS symbols outside the foreign gNB's cyclic-prefix margin, while TA updates introduce further timing variations.
\emph{Reception:} Foreign SRS arrive \emph{buried}: under potentially much stronger uplink data transmissions from locally served UEs. Mutual SRS interference may also arise when local and foreign UEs use the same comb.
\emph{Real time:} the foreign UE's spatial covariance must be tracked at every SRS occasion without disrupting the gNB's real-time processing.

Prior work on inter-operator spectrum sharing relies on central coordinators or RAN intelligent controllers (RICs)~\cite{li2014coordination,testolina2024sharing}, while null-forming coexistence schemes assume knowledge of the victim channel~\cite{zhang2008multiantenna}. RUN-O-RAN~\cite{bernazzoli2026runoran} enables neighboring gNBs to process SRSs from non-served UEs, but within a single operator, for time-of-arrival localization, and using replayed baseband traces. Real-time RAN applications (dApps)~\cite{doro2022dapps} and their OCUDU runtime~\cite{oshea2026ocudu,feraudo2026e3} enable slot-rate access to the uplink resource grid, but have not been used for cross-gNB channel acquisition. To our knowledge, no existing system enables real-time channel acquisition of foreign UEs at another operator's gNB.

This paper closes this gap with three contributions:
\begin{itemize}
  \item An O-RAN architecture in which an xApp brokers SRS configurations and TA across operators, while gNB-local dApps exploit this information to overhear foreign SRSs via an E3--E2 bridge implemented in OCUDU. No other information cross operator boundaries (Sec.~\ref{sec:arch}).
  \item A real-time foreign-SRS receiver that maps slots across independent frame numberings, blindly estimates timing offsets, reconstructs SRSs across symbols, and avoids resource conflicts with locally served UEs. (Sec.~\ref{sec:acq}).
  \item An over-the-air prototype with two operators, two commercial UEs, and both UL and DL operation (Sec.~\ref{sec:proto}).
\end{itemize}

\vspace{-0.14cm}
\section{Cross-Operator SRS Sharing Architecture}
\label{sec:arch}

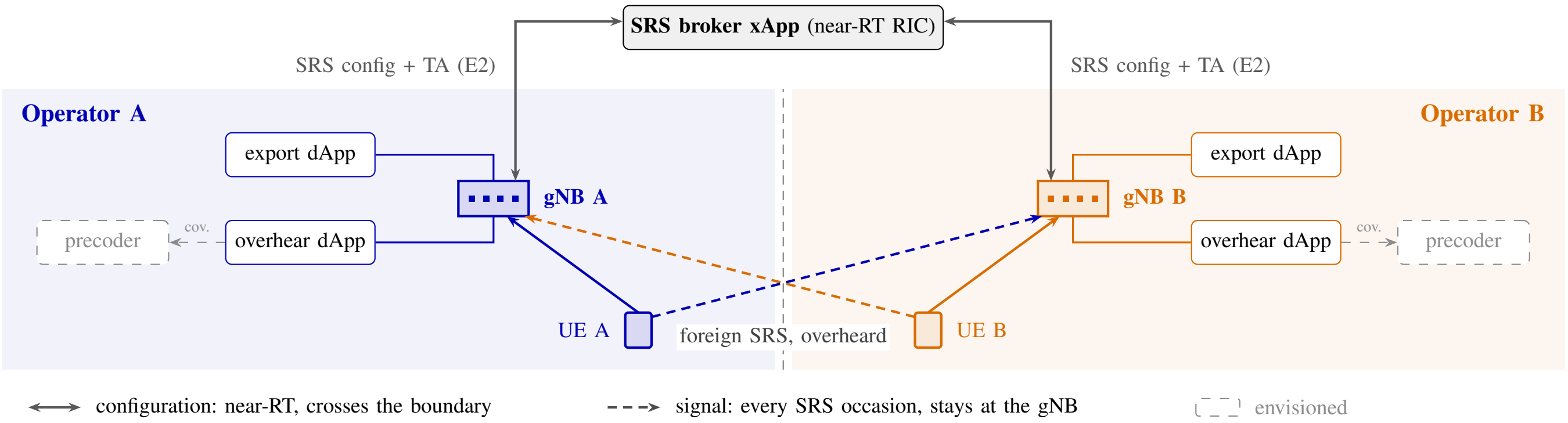
\begin{figure*}[t]
  \centering
  \ifmarketarch
\colorlet{opA}{blue!70!black}
\colorlet{opB}{orange!85!black}
\colorlet{xcol}{black!65}
\colorlet{envis}{black!45}
\begin{tikzpicture}[
    font=\scriptsize,
    >={Stealth[length=4pt]},
    box/.style={draw, rounded corners=2pt, fill=white, align=center, inner sep=2.5pt, minimum height=0.5cm},
    envbox/.style={draw=envis, dashed, rounded corners=2pt, fill=white, align=center, inner sep=2.5pt,
                   minimum height=0.5cm, text=envis},
    ctrl/.style={<->, draw=xcol, thick},
  ]

  \fill[opA!5] (0,0.75) rectangle (8.8,3.95);
  \fill[opB!6] (9.0,0.75) rectangle (17.8,3.95);
  \draw[densely dashed, black!50] (8.9,0.75) -- (8.9,3.95);
  \node[anchor=north west, text=opA, font=\footnotesize\bfseries] at (0.1,3.9) {Operator A};
  \node[anchor=north east, text=opB, font=\footnotesize\bfseries] at (17.7,3.9) {Operator B};

  \node[box, fill=black!4, line width=0.9pt, text width=6.3cm, align=left, inner sep=4pt] (xapp) at (8.9,5.35)
    {{\centering\footnotesize\textbf{SRS broker xApp} {\scriptsize(near-RT RIC)}\par}\smallskip
     \begin{tabular}{@{}p{2.35cm}@{\hspace{2mm}}p{3.75cm}@{}}
       \textit{implemented} & \textcolor{envis}{\textit{envisioned}}\\[1pt]
       $\bullet$ SRS config + TA relay & \textcolor{envis}{$\bullet$ who protects whom (policy)}\\
       $\bullet$ UE registry, TA ledger & \textcolor{envis}{$\bullet$ SRS resource split}\\
       & \textcolor{envis}{$\bullet$ pricing: protection, information}\\
       & \textcolor{envis}{$\bullet$ fair-use audit (regulator)}
     \end{tabular}};

  \def\opside#1#2#3#4#5{
    \node[box, draw=#1, minimum width=1.7cm] (exp#5) at (#2,3.2) {export dApp};
    \node[box, draw=#1, minimum width=1.7cm] (ovh#5) at (#2,2.2) {overhear dApp};
    \node[envbox, minimum width=1.5cm] (pre#5) at (#4,2.2) {precoder};
    \draw[->, envis, dashed] (ovh#5) -- (pre#5) node[midway, above, font=\tiny] {cov.};
    \begin{scope}[shift={(#3,2.7)}]
      \draw[#1, thick, fill=#1!15] (-0.4,-0.2) rectangle (0.4,0.2);
      \foreach \x in {-0.25,-0.08,0.08,0.25}
        \fill[#1] (\x-0.035,-0.035) rectangle (\x+0.035,0.035);
    \end{scope}
    \node[text=#1, font=\scriptsize\bfseries, anchor=west] at (#3+0.45,2.7) {gNB #5};
    \draw[#1, semithick] (exp#5) -| (#3,2.9);
    \draw[#1, semithick] (ovh#5) -| (#3,2.5);
  }%
  \opside{opA}{3.4}{5.6}{1.15}{A}
  \opside{opB}{14.4}{12.2}{16.65}{B}

  \draw[ctrl] (5.85,2.9) -- (5.85 |- xapp.south);
  \draw[ctrl] (11.95,2.9) -- (11.95 |- xapp.south);
  \node[anchor=east, text=xcol] at (5.75,3.75) {SRS config + TA (E2)};
  \node[anchor=west, text=xcol] at (12.05,3.75) {SRS config + TA (E2)};

  \draw[opA, thick, rounded corners=1pt, fill=opA!15] (7.1,1.0) rectangle (7.4,1.4);
  \node[text=opA, anchor=east] at (7.05,1.2) {UE A};
  \draw[opB, thick, rounded corners=1pt, fill=opB!15] (10.4,1.0) rectangle (10.7,1.4);
  \node[text=opB, anchor=west] at (10.75,1.2) {UE B};
  \draw[->, opA, thick] (7.25,1.4) -- (5.75,2.5);
  \draw[->, opB, thick] (10.55,1.4) -- (12.05,2.5);
  \draw[->, opB, thick, densely dashed] (10.4,1.35) -- (5.95,2.5);
  \draw[->, opA, thick, densely dashed] (7.4,1.35) -- (11.85,2.5);
  \node[fill=white, inner sep=1pt, text=black!75] at (8.9,1.12) {foreign SRS, overheard};

  \draw[ctrl] (0.3,0.32) -- (0.9,0.32);
  \node[anchor=west] at (0.95,0.32) {configuration: near-RT, crosses the boundary};
  \draw[->, black!70, thick, densely dashed] (6.9,0.32) -- (7.5,0.32);
  \node[anchor=west] at (7.55,0.32) {signal: every SRS occasion, stays at the gNB};
  \draw[envis, dashed, rounded corners=1pt] (13.6,0.22) rectangle (14.1,0.42);
  \node[anchor=west, text=envis] at (14.15,0.32) {envisioned};
\end{tikzpicture}\else\ifminarch
\colorlet{opA}{blue!70!black}
\colorlet{opB}{orange!85!black}
\colorlet{xcol}{black!65}
\colorlet{envis}{black!45}
\begin{tikzpicture}[
    font=\scriptsize,
    >={Stealth[length=4pt]},
    box/.style={draw, rounded corners=2pt, fill=white, align=center, inner sep=2.5pt, minimum height=0.5cm},
    envbox/.style={draw=envis, dashed, rounded corners=2pt, fill=white, align=center, inner sep=2.5pt,
                   minimum height=0.5cm, text=envis},
    ctrl/.style={<->, draw=xcol, thick},
  ]

  \fill[opA!5] (0,0.75) rectangle (8.8,3.95);
  \fill[opB!6] (9.0,0.75) rectangle (17.8,3.95);
  \draw[densely dashed, black!50] (8.9,0.75) -- (8.9,3.95);
  \node[anchor=north west, text=opA, font=\footnotesize\bfseries] at (0.1,3.9) {Operator A};
  \node[anchor=north east, text=opB, font=\footnotesize\bfseries] at (17.7,3.9) {Operator B};

  \node[box, fill=black!6, minimum width=3.4cm] (xapp) at (8.9,4.65)
    {\textbf{SRS broker xApp} (near-RT RIC)};

  \def\opside#1#2#3#4#5{
    \node[box, draw=#1, minimum width=1.7cm] (exp#5) at (#2,3.2) {export dApp};
    \node[box, draw=#1, minimum width=1.7cm] (ovh#5) at (#2,2.2) {overhear dApp};
    \node[envbox, minimum width=1.5cm] (pre#5) at (#4,2.2) {precoder};
    \draw[->, envis, dashed] (ovh#5) -- (pre#5) node[midway, above, font=\tiny] {cov.};
    \begin{scope}[shift={(#3,2.7)}]
      \draw[#1, thick, fill=#1!15] (-0.4,-0.2) rectangle (0.4,0.2);
      \foreach \x in {-0.25,-0.08,0.08,0.25}
        \fill[#1] (\x-0.035,-0.035) rectangle (\x+0.035,0.035);
    \end{scope}
    \node[text=#1, font=\scriptsize\bfseries, anchor=west] at (#3+0.45,2.7) {gNB #5};
    \draw[#1, semithick] (exp#5) -| (#3,2.9);
    \draw[#1, semithick] (ovh#5) -| (#3,2.5);
  }%
  \opside{opA}{3.4}{5.6}{1.15}{A}
  \opside{opB}{14.4}{12.2}{16.65}{B}

  \draw[ctrl] (5.85,2.9) |- ([yshift=2pt]xapp.west);
  \draw[ctrl] (11.95,2.9) |- ([yshift=2pt]xapp.east);
  \node[anchor=east, text=xcol] at (5.75,4.2) {SRS config + TA (E2)};
  \node[anchor=west, text=xcol] at (12.05,4.2) {SRS config + TA (E2)};

  \draw[opA, thick, rounded corners=1pt, fill=opA!15] (7.1,1.0) rectangle (7.4,1.4);
  \node[text=opA, anchor=east] at (7.05,1.2) {UE A};
  \draw[opB, thick, rounded corners=1pt, fill=opB!15] (10.4,1.0) rectangle (10.7,1.4);
  \node[text=opB, anchor=west] at (10.75,1.2) {UE B};
  \draw[->, opA, thick] (7.25,1.4) -- (5.75,2.5);
  \draw[->, opB, thick] (10.55,1.4) -- (12.05,2.5);
  \draw[->, opB, thick, densely dashed] (10.4,1.35) -- (5.95,2.5);
  \draw[->, opA, thick, densely dashed] (7.4,1.35) -- (11.85,2.5);
  \node[fill=white, inner sep=1pt, text=black!75] at (8.9,1.12) {foreign SRS, overheard};

  \draw[ctrl] (0.3,0.32) -- (0.9,0.32);
  \node[anchor=west] at (0.95,0.32) {configuration: near-RT, crosses the boundary};
  \draw[->, black!70, thick, densely dashed] (6.9,0.32) -- (7.5,0.32);
  \node[anchor=west] at (7.55,0.32) {signal: every SRS occasion, stays at the gNB};
  \draw[envis, dashed, rounded corners=1pt] (13.6,0.22) rectangle (14.1,0.42);
  \node[anchor=west, text=envis] at (14.15,0.32) {envisioned};
\end{tikzpicture}\else
\colorlet{opA}{blue!70!black}
\colorlet{opB}{orange!85!black}
\colorlet{xcol}{black!65}
\colorlet{envis}{black!45}
\begin{tikzpicture}[
    font=\scriptsize,
    >={Stealth[length=4pt]},
    box/.style={draw, rounded corners=2pt, fill=white, align=center, inner sep=2.5pt},
    envbox/.style={draw=envis, dashed, rounded corners=2pt, fill=white, align=center,
                   inner sep=2.5pt, text=envis},
    ctrl/.style={->, draw=xcol, thick},
    e3/.style={<->, draw=opA, semithick},
  ]

  \fill[opA!5]  (0,1.1) rectangle (8.8,6.0);
  \fill[opB!6]  (9.0,1.1) rectangle (17.8,6.0);
  \draw[densely dashed, black!50] (8.9,1.1) -- (8.9,6.0)
    node[pos=0.88, sloped, above, black!55, font=\tiny] {operator boundary};
  \node[anchor=north west, text=opA, font=\footnotesize\bfseries] at (0.1,5.95) {Operator A};
  \node[anchor=north east, text=opB, font=\footnotesize\bfseries] at (17.7,5.95) {Operator B};

  \node[box, fill=black!6, text width=6.6cm] (xapp) at (8.9,6.75)
    {{\footnotesize\textbf{SRS registry \& broker xApp}} (shared near-RT RIC)\\
     registry keyed by [gNB, RNTI] $\cdot$ overhearing policy $\cdot$ fan-out $\cdot$ TA ledger};

  \node[box, draw=opA, text width=2.9cm] (expA) at (1.75,4.85)
    {\textbf{Exporting dApp}\\own UEs' SRS config + TA};
  \node[box, draw=opA, text width=2.9cm] (rxA) at (1.75,3.3)
    {\textbf{Overhear dApp}\\slot map $\cdot$ foreign config\\[2pt]
     \textbf{Overhearing module} (Class C)\\$\tau$ search $\cdot$ splice $\cdot$ check\\
     $\rightarrow$ foreign covariance};
  \node[envbox, text width=2.9cm] (precA) at (1.75,1.7)
    {null-forming precoder\\(envisioned)};
  \draw[->, envis, dashed] (rxA.south) -- (precA.north);

  \draw[opA, rounded corners=2pt, fill=white] (4.0,3.3) rectangle (5.6,5.75);
  \node[box, draw=opA, text width=1.35cm, font=\tiny] (e2A) at (4.8,5.2)
    {\textbf{E2 agent}\\+ E2SM-DAPP};
  \node[box, draw=opA, text width=1.35cm, font=\tiny] (e3A) at (4.8,3.95)
    {\textbf{E3 agent}};
  \draw[<->, opA, semithick] (e3A.north) -- (e2A.south)
    node[midway, right, font=\tiny, text=opA, inner sep=1pt] {bridge};
  \node[text=opA, font=\scriptsize\bfseries] at (4.8,3.5) {gNB A};
  \draw[e3] (expA.east) -- ++(0.3,0) |- ([yshift=3pt]e3A.west);
  \draw[e3] (rxA.east)  -- ++(0.3,0) |- ([yshift=-3pt]e3A.west);
  \node[text=opA, font=\tiny, anchor=west] at (3.7,4.45) {E3};

  \begin{scope}[shift={(6.6,4.3)}]
    \draw[opA, thick, fill=opA!15] (-0.45,-0.22) rectangle (0.45,0.22);
    \foreach \x in {-0.3,-0.1,0.1,0.3}
      \foreach \y in {-0.08,0.08}
        \fill[opA] (\x-0.04,\y-0.04) rectangle (\x+0.04,\y+0.04);
  \end{scope}
  \draw[opA, thick] (5.6,4.3) -- (6.15,4.3);

  \begin{scope}[shift={(13.2,4.3)}]
    \draw[opB, thick, fill=opB!15] (-0.45,-0.22) rectangle (0.45,0.22);
    \foreach \x in {-0.3,-0.1,0.1,0.3}
      \foreach \y in {-0.08,0.08}
        \fill[opB] (\x-0.04,\y-0.04) rectangle (\x+0.04,\y+0.04);
  \end{scope}
  \draw[opB, rounded corners=2pt, fill=white] (14.2,3.3) rectangle (15.8,5.75);
  \node[text=opB, align=center, font=\tiny] at (15.0,4.75) {\textbf{E2 agent}\\+ E2SM-DAPP\\[3pt]\textbf{E3 agent}};
  \node[text=opB, font=\scriptsize\bfseries] at (15.0,3.5) {gNB B};
  \draw[opB, thick] (13.65,4.3) -- (14.2,4.3);
  \node[box, draw=opB!70, text=opB, text width=1.3cm] (dB) at (16.85,4.3)
    {\textbf{dApps}\\same roles,\\for A's UEs};
  \draw[<->, opB, semithick] (15.8,4.3) -- (dB.west);

  \draw[ctrl] (4.65,5.75) |- ([yshift=3pt]xapp.west);
  \draw[ctrl] ([yshift=-3pt]xapp.west) -| (4.95,5.75);
  \node[anchor=east, align=right, text=xcol] at (4.5,6.75)
    {E2: own SRS config + TA (+ KPIs) $\uparrow$\\foreign UEs' SRS config $\downarrow$};
  \draw[ctrl] (15.15,5.75) |- ([yshift=3pt]xapp.east);
  \draw[ctrl] ([yshift=-3pt]xapp.east) -| (14.85,5.75);
  \node[anchor=west, text=xcol] at (15.3,6.75) {E2 (mirrored)};

  \begin{scope}[shift={(7.0,3.15)}, rotate=-66.6]
    \fill[opA!25] (0,0) ellipse (1.05cm and 0.2cm);
    \draw[opA!60] (0,0) ellipse (1.05cm and 0.2cm);
  \end{scope}
  \draw[opA, thick, rounded corners=1pt, fill=opA!15] (7.25,1.78) rectangle (7.55,2.22);
  \node[text=opA, align=center, anchor=north] at (7.4,1.75) {UE (op.\ A)\\served by gNB A};

  \draw[opB, thick, rounded corners=1pt, fill=opB!15] (11.05,1.78) rectangle (11.35,2.22);
  \node[text=opB, align=center, anchor=north] at (11.2,1.75) {UE (op.\ B)\\overheard by gNB A};
  \draw[->, opB, thick] (11.35,2.22) -- (13.1,4.07)
    node[midway, sloped, below] {SRS (own network)};
  \draw[->, opB, thick, densely dashed] (11.05,2.22) -- (6.95,4.07)
    node[pos=0.45, sloped, above] {foreign SRS, overheard ($\tau$ off)};
  \node[text=red!70!black, font=\small\bfseries] at (10.56,2.45) {$\times$};
  \node[text=envis, anchor=north east, align=right] at (10.45,2.35) {null\\(envisioned)};

  \draw[black!40, rounded corners=2pt] (0.2,0.0) rectangle (17.6,0.95);
  \draw[ctrl] (0.45,0.75) -- (1.15,0.75);
  \node[anchor=west] at (1.25,0.75)
    {\textbf{Crosses the operator boundary} (near-RT, via the xApp, on configuration changes): SRS configurations and TA only.};
  \draw[->, opB, thick, densely dashed] (0.45,0.47) -- (1.15,0.47);
  \node[anchor=west] at (1.25,0.47)
    {\textbf{Stays local} (RT, every SRS occasion): the foreign SRS is overheard and turned into a covariance; KPIs leave only on request.};
  \draw[opA, rounded corners=1pt] (0.55,0.12) rectangle (1.05,0.28);
  \node[anchor=west] at (1.25,0.2) {implemented and measured over the air (this paper)};
  \draw[envis, dashed, rounded corners=1pt] (7.45,0.12) rectangle (7.95,0.28);
  \node[anchor=west, text=envis] at (8.15,0.2) {envisioned, not part of the prototype};
\end{tikzpicture}\fi\fi\vspace{-0.3cm}
  \caption{Cross-operator SRS sharing: a broker xApp relays SRS configurations and TA between the operators' gNBs; at each gNB, a dApp overhears the foreign UE's SRS and estimates its covariance for the envisioned null-forming precoder. \vspace{-0.5cm}}
  \label{fig:arch}
\end{figure*}

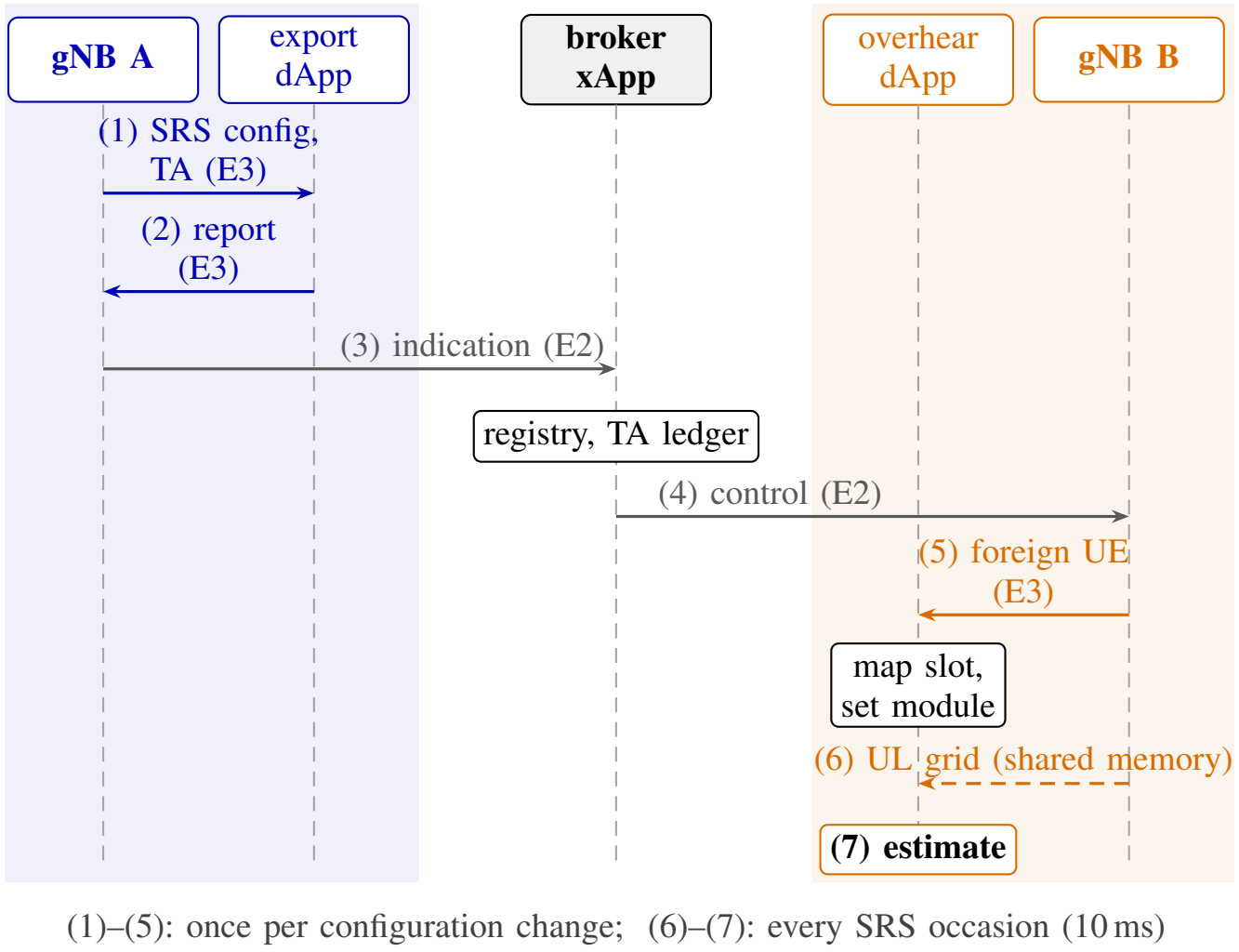
\begin{figure}[t]
  \centering
\colorlet{opA}{blue!70!black}
\colorlet{opB}{orange!85!black}
\colorlet{xcol}{black!65}
\begin{tikzpicture}[
    font=\scriptsize,
    >={Stealth[length=3.5pt]},
    head/.style={draw, rounded corners=2pt, fill=white, align=center, inner sep=2pt,
                 minimum width=1.35cm, minimum height=0.6cm},
    msg/.style={->, semithick},
    lbl/.style={align=center, inner sep=1pt, font=\scriptsize},
    note/.style={draw, rounded corners=1.5pt, fill=white, align=center, inner sep=2pt, font=\scriptsize},
  ]
  \def\gA{0.55} \def\dA{2.05} \def\xa{4.2} \def\dB{6.35} \def\gB{7.85}

  \fill[opA!6] (-0.15,0.4) rectangle (2.8,-5.85);
  \fill[opB!7] (5.6,0.4) rectangle (8.6,-5.85);

  \node[head, draw=opA, text=opA] at (\gA,0) {\textbf{gNB A}};
  \node[head, draw=opA, text=opA] at (\dA,0) {export\\dApp};
  \node[head, fill=black!6]       at (\xa,0) {\textbf{broker}\\\textbf{xApp}};
  \node[head, draw=opB, text=opB] at (\gB,0) {\textbf{gNB B}};
  \node[head, draw=opB, text=opB] at (\dB,0) {overhear\\dApp};
  \foreach \x in {\gA,\dA,\xa,\gB,\dB}
    \draw[densely dashed, black!35] (\x,-0.32) -- (\x,-5.75);

  \draw[msg, opA] (\gA,-0.95) -- (\dA,-0.95) node[lbl, midway, above] {(1) SRS config,\\TA (E3)};
  \draw[msg, opA] (\dA,-1.65) -- (\gA,-1.65) node[lbl, midway, above] {(2) report\\(E3)};
  \draw[msg, xcol] (\gA,-2.2) -- (\xa,-2.2) node[lbl, pos=0.72, above] {(3) indication (E2)};
  \node[note] at (\xa,-2.68) {registry, TA ledger};
  \draw[msg, xcol] (\xa,-3.25) -- (\gB,-3.25) node[lbl, pos=0.3, above] {(4) control (E2)};
  \draw[msg, opB] (\gB,-3.95) -- (\dB,-3.95) node[lbl, midway, above] {(5) foreign UE\\(E3)};
  \node[note] at (\dB,-4.45) {map slot,\\set module};
  \draw[msg, opB, densely dashed] (\gB,-5.15) -- (\dB,-5.15) node[lbl, midway, above] {(6) UL grid (shared memory)};
  \node[note, draw=opB, font=\scriptsize\bfseries] at (\dB,-5.62) {(7) estimate};

  \node[anchor=north, text=black!75, align=center] at (4.2,-5.95) {(1)--(5): once per configuration change;\ \ (6)--(7): every SRS occasion (10\,ms)};
\end{tikzpicture}\vspace{-0.6cm}
  \caption{One SRS configuration change: up through the serving gNB to the broker xApp (1--3), down to the listener's overhear dApp (4--5), then an estimate from every uplink grid (6--7).\vspace{-0.5cm}}
  \label{fig:msc}
\end{figure}

Fig.~\ref{fig:arch} shows two operators, A and B, sharing a carrier: each gNB serves its own UEs while overhearing foreign SRSs. The information required for overhearing (SRS resource configuration, timing, and their updates) is available only at the serving gNB. The architecture enables cross-operator exchange of this information while keeping received signals local to each gNB.

\vspace{-0.12cm}
\subsection{Two Loops, One Boundary}
The architecture separates two timescales. A \emph{configuration loop} runs through the near-real-time (near-RT) RIC: whenever the serving gNB (re)allocates a UE's SRS resources or issues a TA command, an \textit{export dApp} receives the update over E3 (gNB--dApp interface) and forwards it over E2 (RIC--RAN interface) to the broker xApp, which relays it to all gNBs authorized to overhear that UE (Fig.~\ref{fig:msc}).

A \emph{signaling loop} runs in real time within the listening gNB: uplink resource grids are delivered to an \textit{overhear dApp} via shared memory (approximately 600 times per second in our implementation). Only the configuration loop crosses operator boundaries, carrying the SRS configuration, timing information (slot anchor and TA history), and a hashed UE identifier. Baseband samples and estimated foreign channel covariances remain local; derived metrics are shared only at the operator's discretion (Sec.~\ref{sec:outlook}).

\vspace{-0.1cm}
\subsection{Entities}
\emph{Export dApp.} At the serving gNB, the export dApp collects SRS configurations and TA updates for local and foreign UEs from two E3 telemetry streams. It generates self-contained, operator-neutral reports comprising the SRS configuration (including TS~38.211 sequence and resource mapping), a slot anchor (absolute time of a recent SRS occasion), and the TA history, keyed by a hashed RNTI. The dApp has no strict real-time requirements and sanitizes reports before forwarding them to the shared broker xApp.

E3 exposes scheduled SRS resources and TA events not available through existing E2 service models. It also enables future per-slot control, such as SRS activation, under broker-defined policies.

\emph{SRS registry and broker xApp.} Broker xApp is the only entity with visibility across all gNBs. It maintains a registry of UEs with their latest SRS configuration and epoch, a TA ledger per-UE as in RUN-O-RAN~\cite{bernazzoli2026runoran}, and a list of listening dApps. It distributes foreign UE configurations to authorized listeners and enforces inter-operator policies (e.g., overhearing permissions and interference limits). Both operators' gNBs connect to its RIC over E2, exchanging only configurations and hashed identifiers. We envision the broker as a shared authority for the band, hosted by a neutral party (e.g., a regulator) or by either operator under a sharing agreement. This is a role not currently defined by O-RAN.

\emph{Overhear dApp.} At the listening gNB, a control component registers with the broker xApp, receives foreign UE configurations, maps their SRS occasions onto the local slot numbering using the relayed anchors, and configures the overhearing module (Sec.~\ref{sec:acq}). The latter is a native Class~C dApp~\cite{oshea2026ocudu} that processes every uplink grid in a separate process, isolating gNB slot processing from dApp delays and failures. This includes uplink slots with no locally scheduled transmissions, which may still carry foreign SRS.

\vspace{-0.14cm}
\subsection{Platform and New Interfaces}
We build on the OCUDU dApp platform~\cite{oshea2026ocudu}, which provides the E3 agent, dApp runtime, and Class~C contract. Our extensions include two E3 telemetry streams, an E2 bridge, sharing messages, the broker xApp, and the dApps, all to be released as open source.
The bridge, originally proposed alongside E3~\cite{lacava2025dapps}, implements an E2SM-DAPP RAN function within the gNB's E2 agent, carrying dApp reports upstream and xApp controls downstream to named dApps. Opaque payloads allow applications to evolve without rebuilding the gNB. Our reports adopt the TS~38.331 \texttt{SRS-Config} field names to facilitate migration to a future typed service model. Existing E2SM-RC and E2SM-LLC service models address only locally served UEs and do not expose TA~\cite{oran-e2sm-rc,oran-e2sm-llc}, while NRPPa supports intra-operator SRS configuration exchange~\cite{3gpp-ts38455}. Our extension enables cross-operator configuration exchange for SRS reception at non-serving gNBs.

\vspace{-0.14cm}
\section{Receiving a Foreign SRS}
\label{sec:acq}

\begin{figure}[t]
  \centering
  \subfloat[]{\includegraphics[width=\columnwidth]{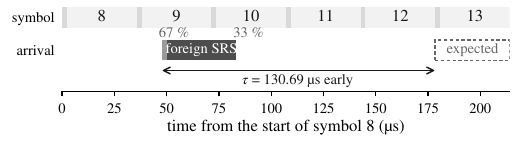}\label{fig:timing-a}}\\[-4mm]
  \subfloat[]{\includegraphics[width=0.49\columnwidth]{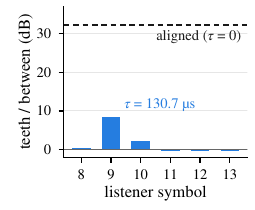}\label{fig:timing-b}}\hfill
  \subfloat[]{\includegraphics[width=0.49\columnwidth]{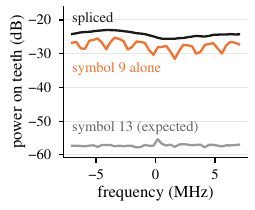}\label{fig:timing-c}}
  \caption{A foreign SRS $130.69\,\mu$s early, the largest start-up offset in our lab (recorded over the air, processed offline). (a)~It lands in symbols 9--10 instead of 13 (share per DFT window). (b)~Comb contrast per symbol, against an aligned arrival: the cut SRS is no longer a comb. (c)~Power on the teeth: symbol 13 holds only noise, and the splice gains 3.3\,dB over symbol 9 alone.\vspace{-0.5cm}}
  \label{fig:timing}
\end{figure}

Foreign SRS reception at a non-serving gNB is affected by two main impairments: timing misalignment and interference from locally served UEs.

\vspace{-0.15cm}
\subsection{Timing Misalignment and Interference}
The foreign UE applies the TA commanded by its serving gNB. Timing variations induced by TA updates can be compensated using the TA information relayed by the SRS broker. Therefore, its SRS reaches the listener with a timing offset $\tau = (d_L - d_S)/c + \Delta$, where $d_S$ and $d_L$ are the UE's distances to the serving and listening gNBs, respectively, and $\Delta$ is their frame timing offset ($\tau > 0$ denotes late arrival). In our laboratory, the gNBs are meters apart and $\tau$ is dominated by $\Delta$, which varies between gNB restarts. In a synchronized deployment, differential propagation delays dominate, contributing approximately 3.3\,$\mu$s per kilometre of additional path length.

Timing misalignment must be addressed on two scales. First, independent frame and slot numbering requires mapping each foreign SRS occasion onto the listener's slot numbering. Second, within each slot, $\tau$ shifts the SRS relative to the listener's OFDM symbol boundaries. Within half a cyclic prefix (1.17\,$\mu$s at 30\,kHz), this introduces only subcarrier-dependent phase rotations; beyond this margin, the SRS spans adjacent DFT windows, causing spectral leakage outside its comb. Fig.~\ref{fig:timing} illustrates an over-the-air example: an SRS configured in symbol 13 arrives across symbols 9--10, losing its comb structure.

Foreign SRS reception is further affected by potentially much stronger transmissions from locally served UEs that occupy the same resources, including uplink data, DM-RS, and SRS transmissions, particularly when both operators allocate the same comb.

\vspace{-0.14cm}
\subsection{The Receiver, Step by Step}
The overhear dApp exploits the information provided by the architecture of Sec.~\ref{sec:arch} through five processing steps:
\begin{enumerate}
  \item \emph{Occasion mapping.} Using the relayed slot anchor, the listener maps each foreign SRS occasion onto its local slot numbering.

  \item \emph{Offset search.} The module identifies symbols containing comb energy and estimate $\tau$ on the sampling grid (43.4\,ns at 23.04\,Msps), ranking candidates by the correlation between the reconstructed SRS and the expected sequence. The inter-gNB timing offset, common to all UEs served by the same gNB, is estimated once per gNB start. Subsequent per-occasion estimates track UE-specific timing variations within cyclic-prefix margins.

  \item \emph{SRS reconstruction.} Given $\tau$, an exact linear model maps the SRS spectrum onto all overlapping DFT windows, including the first symbol of the next slot when necessary. Least-squares estimation across these windows reconstructs the SRS.

   \item \emph{Own-UE exclusion.} Strong interfering transmissions on other comb offsets are detected and excluded from the fit. Same-comb SRS collisions require either inter-operator resource coordination at the broker or receiver-side separation. We implement the latter: the module jointly fits both UEs by least squares over a few taps around their respective delays, incorporating the foreign "SRS reconstruction" model. It then subtracts the local UE's contribution and applies the subsequent channel estimator to the residual. This requires the local UE's SRS configuration, available at the overhear dApp, and distinct SRS sequence roots, ensured in our setup by distinct cell identities.

   \item \emph{Validation and covariance estimation.} An occasion is accepted only if it exhibits sufficient correlation with the expected SRS sequence, regenerated from the relayed sequence group, number, and cyclic shift (TS~38.211). Despreading yields the channel estimate $\hat{\mathbf{h}}^{(o)}[k] \in \mathbb{C}^{N_r}$ across $N_r$ receive antennas for each occasion $o$ and comb tooth $k$. The spatial covariance is estimated by averaging over frequency and time:
    \begin{equation}
      \hat{\mathbf{R}}_v = \frac{1}{|\mathcal{O}|\,M}
      \sum_{o\in\mathcal{O}}\sum_{k=1}^{M}
      \hat{\mathbf{h}}^{(o)}[k]\hat{\mathbf{h}}^{(o)}[k]^{H},
      \label{eq:cov}
    \end{equation}
    where $M$ is the number of comb teeth and $\mathcal{O}$ comprises the validated occasions within a 1\,s window (up to 100 at a 10\,ms period). Summing $\hat{\mathbf{R}}_v$ over foreign UEs yields the cross-operator victim covariance $\Rcross$ required by cooperative null-forming frameworks~\cite{ceresoli2026shades}.
\end{enumerate}

\section{Over-the-Air Prototype}
\label{sec:proto}

Each gNB runs OCUDU with the dApp platform~\cite{oshea2026ocudu} on an n78 TDD carrier (30\,kHz subcarrier spacing, 51 PRBs) using a two-antenna USRP B210. FlexRIC hosts the xApp, and the entire system runs on a single Intel i7-1260P host without hardware acceleration. Two operators share the carrier: gNB~A serves a smartphone on PLMN 00101, and gNB~B serves a Sierra EM9191 modem on PLMN 00102, each overhearing the other's UE. Both UEs transmit single-port SRSs every 10\,ms, using comb~4 with $M=120$ teeth in the last slot symbol, consistently with the single-antenna victim model adopted by cooperative precoders. Two laboratory conditions simplify the deployment: the gNBs share a host and reference clock, and the operators share the core network except for separate AMFs. Nevertheless, the common clock does not eliminate the timing misalignment described in Sec.~\ref{sec:acq}, preserving the relevance of our approach to real-world deployments.

\vspace{-0.14cm}
\subsection{Configuration and Timing Acquisition}
The configuration loop successfully tracked all induced changes. Following UE reattachment with a new RNTI and SRS resource, the listener produced its first estimate within 1.7--2.2\,s, including initial slot mapping and the first 1\,s averaging window, and subsequently updated it at every SRS occasion while retaining $\tau$ (Fig.~\ref{fig:msc}). Following a gNB restart, the xApp detected the returning node and the listener blindly reacquired $\tau$. Across restarts, approximately half of the offsets fell within the cyclic-prefix margin; the others reached tens of microseconds in either direction, with one early arrival of 130\,$\mu$s (Fig.~\ref{fig:timing}). Since the foreign UE's TA remained constant, these variations primarily reflect inter-gNB start-up offsets; practical deployments introduce additional UE-specific propagation delays.

\vspace{-0.14cm}
\subsection{Interference and Collision Mitigation}
During bidirectional operation, locally served UEs transmit in the same uplink slots as foreign UEs. Their reference signals initially misled the energy-based offset search. Sequence-based candidate ranking and masking of stronger local SRSs on adjacent comb offsets recovered the correct $\tau$ in all  cases.

When both operators allocated identical SRS resources (comb, slot, symbol, and PRBs), the sequence-validation rate dropped to 0--30\,\% with the baseline estimator. Joint estimation restored this rate to over 99.9\,\% in both directions across three over-the-air collision experiments totaling 19\,min, with an SNR penalty of a few dB relative to collision-free operation. In the longest experiment, the estimated covariance matched its collision-free counterpart at the same UE placement. Replaying captured grids with and without local SRS cancellation increased the validation rate from 0 to 100\,\% when the local SRS was approximately 15\,dB stronger. Separation is ultimately limited by radio impairments, which leave residual interference approximately 30\,dB below the local signal. These results were obtained at a single laboratory placement.

SRS collisions also caused UE link failures at the serving gNB, beyond the overhear dApp's control. Collision avoidance through broker-based SRS resource partitioning is therefore complementary to receiver-side separation and relevant to network operation beyond foreign channel acquisition.

\vspace{-0.14cm}
\subsection{Real-Time Performance}
Each overhearing module processed all 100 SRS occasions/s without grid drops, consuming approximately 3\,\% of one CPU core. Initial offset acquisition took a fraction of a second, while one-way experiments exhibited no gNB real-time failures. These results suggest computational headroom for additional foreign UEs, although scalability remains untested.

Bidirectional experiments lasting up to 2.5\,h sustained 100 SRS occasions/s per gNB without missing an estimation window. Outside collisions, the sequence-validation rate exceeded 90\,\%, with estimation quality varying across directions depending on UE placement.
\vspace{-0.1cm}
\section{Conclusion and Outlook}
\label{sec:outlook}

We demonstrated over-the-air channel acquisition of foreign UEs at a competing operator's gNB using standard SRSs and unmodified UEs. A broker xApp exchanges SRS configurations and timing information across operators, while a overhear dApp reconstructs misaligned and interfered SRSs and estimates their spatial covariance at every occasion.

Three research directions emerge. First, \emph{closed-loop cooperation}: integrating the estimated covariance into cooperative precoders requires a downlink precoding interface and larger antenna arrays. Joint estimation already provides the local UE's channel, while the achieved interference suppression offers a natural measure of covariance estimation accuracy. Second, \emph{hierarchical control}: leveraging its cross-operator visibility, the broker defines sharing policies, such as SRS resource partitioning to prevent collisions, while gNB-local dApps enforce them at slot level. 
Third, \emph{field validation}: geographically separated gNBs require tracking propagation delays under mobility, even with synchronized clocks.

Finally, practical adoption raises standardization and governance challenges: defining a service model for SRS configurations and TA, establishing the authority of a shared inter-operator broker, and designing regulatory mechanisms for fair spectrum sharing, potentially based on self-reported metrics.
\vspace{-0.2cm}
\bibliographystyle{IEEEtran}
\bibliography{references}

\end{document}